\documentclass[11pt]{article}
\usepackage{latexsym,bm,graphicx,color,xcolor,nicefrac,titletoc,enumerate,amsmath,amssymb,xfrac,xcolor,physics,cite,setspace}

\usepackage{booktabs}        
\usepackage{threeparttable}  

\usepackage[T1]{fontenc}

\usepackage[nottoc]{tocbibind} 

\usepackage{hyperref}
\hypersetup{linktocpage=true,colorlinks=true,linkcolor=blue,citecolor=blue,urlcolor=blue}

\usepackage[skip=3pt plus1pt, indent=20pt]{parskip}

\usepackage[bottom]{footmisc}

\usepackage{geometry}
\usepackage{titlesec}
\titleformat{\section}{\large\bfseries\sffamily}{\thesection}{0.5em}{}
\titleformat{\subsection}{\normalfont\bfseries\sffamily}{\thesubsection}{0.5em}{}
\titleformat{\subsubsection}{\normalsize\itshape\sffamily}{\thesubsubsection}{0.5em}{}
\titleformat*{\paragraph}{\normalsize\bfseries\sffamily}

\numberwithin{equation}{section}

\def\a{\alpha}
\def\b{\beta}
\def\g{\gamma}
\def\G{\Gamma}
\def\d{\delta}

\def\e{\epsilon}

\def\f{\phi}
\def\vf{\varphi}

\def\p{\psi}

\def\k{\kappa}
\def\l{\lambda}
\def\L{\Lambda}
\def\m{\mu}
\def\n{\nu}
\def\r{\rho}
\def\s{\sigma}

\def\th{\theta}

\def\x{\xi}
\def\z{\zeta}

\def\pd{\partial}
\def\nab{\nabla}

\def\nn{\nonumber}

\newcommand{\sq}{\sqrt}
\newcommand{\sqdet}{\sq{-g}}

\newcommand{\cE}{\mathcal{E}}

\newcommand{\cG}{\mathcal{G}}

\newcommand{\cL}{\mathcal{L}}

\newcommand{\cO}{\mathcal{O}}
\newcommand{\cN}{\mathcal{N}}
\newcommand{\cR}{\mathcal{R}}

\newcommand{\Lm}{\cL_\text{m}}
\newcommand{\Ired}{I_{\text{red}}}
\newcommand{\Lred}{L_{\text{red}}}

\newcommand{\mail}[1]{\href{mailto:#1}{{\tt #1}}}

\providecommand{\Ilog}{I_{\rm log}}
\newcommand{\Gvt}{\cG^{\rm vt}}
\newcommand{\Gst}{\cG^{\rm st}}

\begin{document}

\begin{titlepage}
	\begin{center}
		{\Large \bf \sffamily Holographic c-theorem for the 3d vector-tensor\\ Einstein-Gauss-Bonnet theory}
	\end{center}
	\begin{center}
		\vspace{10pt}
		{{\bf \sffamily Hikmet {\"O}z{\c{s}}ahin}}
		\\[4mm]
		{\small
			{\it Department of Physics, Faculty of Arts and Sciences,\\ Sinop University, 57000 Sinop, T\"{u}rkiye}\\[2mm]
			{\it E-mail:} {\mail{h.ozsahin@sinop.edu.tr}}
		}
		\vspace{2mm}
	\end{center}

	\noindent We show that the three-dimensional Einstein-Gauss-Bonnet theory obtained by regularizing the Gauss-Bonnet invariant within Weyl geometry, a vector-tensor theory of the generalized Proca class, admits a holographic c-theorem for arbitrary values of the coupling. In the minisuperspace of domain wall solutions the equation of the Weyl vector is algebraic and a perfect square, which locks the vector to the gradient of the warp factor along any flow driven by matter obeying the null energy condition and allows the condition to be integrated into a monotonic c-function. The resulting central charge is linear in the coupling and matches the coefficient of the logarithmic divergence of the Euclidean on-shell action on the sphere, which we compute exactly. On gradient configurations the Weyl-regularized invariant is minus the conformally regularized one, so that the c-function is that of the scalar-tensor theory with the sign of the coupling reversed, with the shift-symmetry current of the scalar set to zero by the vector equation rather than by regularity. We extend the result to the theory containing both invariants, where the domain wall sector splits into four branches with effective couplings $0$, $-\a$, $\b$ and $\b-\a$, and the choice $\a = \b$ that produces regular black holes is indistinguishable from general relativity. Relaxing the boost, we find that the AdS$_3$ vacuum is dressed by a one-parameter family of Weyl vectors of constant norm, the vacuum image of the global symmetry responsible for the hair of the black holes, and that neither the boost-breaking nor the null members of this family can support a flow: the hair is invisible to the c-theorem.

	\tableofcontents
\end{titlepage}

\section{Introduction}\label{sec:intro}
The Gauss-Bonnet invariant does not contribute to the field equations in fewer than five dimensions. The attempt of \cite{Glavan:2019inb} to extract a non-trivial contribution by rescaling the coupling as $\a \to \a/(d-4)$ and then taking $d \to 4$ does not define a consistent theory \cite{Gurses:2020ofy, Gurses:2020rxb}, but well-defined regularizations exist \cite{Fernandes:2020nbq, Lu:2020iav, Kobayashi:2020wqy, Hennigar:2020lsl}: taking the difference of the Gauss-Bonnet actions of two conformally related metrics, or performing a Kaluza-Klein reduction on a conformally flat internal space, produces a scalar-tensor theory of the Horndeski class \cite{Horndeski:1974wa} in which the would-be factor $(d-4)$ cancels against the rescaled coupling. In three dimensions, where the relevant factor is $(d-3)$, the same procedures give a scalar-tensor 3d Einstein-Gauss-Bonnet theory \cite{Hennigar:2020fkv}, which admits a simple asymptotically AdS$_3$ black hole with secondary scalar hair and was extended to the cubic Lovelock invariant in \cite{Alkac:2022fuc} and to all orders in \cite{Colleaux:2020wfv, Fernandes:2025eoc}.

These 3d theories turn out to be an unusually good laboratory for holography. The semi-classical entropy of their static black holes can be reproduced from the Cardy formula once the ground state is identified with the soliton obtained by a double Wick rotation \cite{Correa:2010hf, Correa:2011dt, Correa:2012rc, Alkac:2024hvu}, and the theories admit a holographic c-theorem \cite{Freedman:1999gp, Myers:2010xs, Myers:2010tj, Sinha:2010ai}: a function of the radial coordinate that is monotonic along any domain wall driven by matter obeying the null energy condition (NEC), and whose value at the boundary matches the coefficient of the Weyl anomaly \cite{Alkac:2023mvr}. The proof was recently extended to all orders in the tower of regularized Lovelock invariants \cite{Alkac:2025xxx}, where it rests on two facts: in the minisuperspace of domain walls the equation of the Horndeski scalar is a total derivative at every order, which forces the derivative of the scalar to equal that of the warp factor along the flow, and the NEC then takes a form that can be integrated once in the warp factor. The scalar profile of the vacuum is linear in the radial coordinate and breaks the special conformal transformations, so the dual theory is scale-invariant but not conformal, and the central charge has to be defined through the logarithmic divergence of the on-shell action on S$^2$ \cite{Henningson:1998gx}.

Very recently, a different regularization of the Gauss-Bonnet invariant was proposed in \cite{Charmousis:2025jpx}, based on Weyl geometry \cite{BeltranJimenez:2014iie}. One computes the Gauss-Bonnet invariant of a torsionless Weyl connection, whose non-metricity is carried by a vector $W_\m$, subtracts the Levi-Civita one, and rescales the coupling. The result is a vector-tensor theory of the generalized Proca class \cite{Heisenberg:2014rta}. In four dimensions this theory admits asymptotically flat black holes with primary hair \cite{Charmousis:2025jpx, Lutfuoglu:2025ldc}, an integration constant in the metric that is independent of the mass. The three-dimensional version was constructed in \cite{Alkac:2025zzi} (see also \cite{Liu:2025dqg}): it is defined by the regularized invariant
\begin{equation}\label{Gvt}
	\Gvt = -4 G^{\m\n} W_\m W_\n - 4 W^2 \nab_\m W^\m - 2 W^4, \qquad W^2 \equiv W_\m W^\m, \quad W^4 \equiv (W^2)^2,
\end{equation}
and admits asymptotically AdS$_3$ black holes with an additional integration constant $q$ in the metric function, supported by the time component of $W$. For the theory containing both the scalar-tensor and the vector-tensor invariants, with couplings $\a$ and $\b$, the choice $\a = \b$ produces regular black holes \cite{Alkac:2025zzi, Alkac:2025jhx}. The thermodynamics of these solutions shows that $q$ is in fact a secondary hair \cite{Alkac:2026xx}.

Given the role of the scalar-tensor theory in testing holographic ideas, it is natural to ask whether its vector-tensor cousin shares its holographic properties, and in particular whether it admits a holographic c-theorem. This is the question we address here. The answer is yes, and the mechanism is at once simpler and more constrained than in the scalar case. On the domain wall, boundary Poincar\'e invariance allows only a radial component of the Weyl vector, and since $\Gvt$ is linear in the derivatives of $W$, the equation of the vector is algebraic. It is moreover a perfect square, $\b\, w (w + A')^2 = 0$, so that away from the trivial branch the vector is locked to the gradient of the warp factor, $W = -\dd{A}$, with no integration constant to fix. The NEC can then be integrated into a c-function, and the central charge is matched by an exact computation of the on-shell action on H$^3$. The key structural fact behind these results is an identity: on gradient configurations the Weyl-regularized invariant is minus the conformally regularized one, which explains why the c-function and the central charge are those of the scalar-tensor theory with $\a \to -\b$, and why the vector theory has fewer branches than the scalar one. The identity extends to the theory with both invariants, where the domain wall sector splits into four branches labelled by an effective coupling $\g \in \{0, -\a, \b, \b - \a\}$. We also examine what the c-theorem can say about the hair. The AdS$_3$ vacuum admits a one-parameter family of Weyl vector dressings of constant norm, the vacuum image of the global symmetry found in \cite{Alkac:2025zzi}, but only the boost-invariant member of the family can carry a flow, and a null Weyl vector, which is the ansatz used in \cite{Liu:2025dqg}, cannot absorb the radial kinetic energy of the matter at all. The hair is invisible to the c-theorem, in agreement with its secondary nature.

The paper is organized as follows. In Section~\ref{sec:setup} we review the theory and the minisuperspace construction of the holographic c-theorem. Section~\ref{sec:ctheorem} contains the c-theorem for the vector-tensor theory and the computation of the central charge from the on-shell action. In Section~\ref{sec:scalar} we explain the relation to the scalar-tensor theory and extend the c-theorem to the theory with both invariants. Section~\ref{sec:hair} studies the boost-breaking and null sectors of the vector. We conclude in Section~\ref{sec:summary}.

\section{Setup}\label{sec:setup}
\subsection{The vector-tensor theory}\label{sec:theory}
For a torsionless Weyl connection $\widetilde{\G}^\a_{\m\n}$ the covariant derivative of the metric does not vanish but is proportional to it, $\widetilde{\nab}_\a g_{\m\n} = -2 g_{\m\n} W_\a$, which fixes the connection in terms of the Levi-Civita one as $\widetilde{\G}^\a_{\m\n} = \G^\a_{\m\n} + \d^\a_\m W_\n + \d^\a_\n W_\m - g_{\m\n} W^\a$. The Gauss-Bonnet invariant of this connection differs from the Levi-Civita one by a total derivative and by terms proportional to $(d-3)(d-4)$ \cite{Charmousis:2025jpx}. Dividing the difference by $d-3$ and setting $d=3$ gives \eqref{Gvt}. We consider the theory
\begin{equation}\label{act}
	I = \frac{1}{\ell_p} \int \dd^3 x \sqdet \left[ R - 2\L_0 + \b\, \Gvt + \Lm \right],
\end{equation}
where $\L_0$ is the bare cosmological constant, $\b$ the coupling constant, and $\Lm$ a matter Lagrangian. The normalization of the gravitational action is chosen such that the central charge of GR is $c = \ell/\ell_p$, which differs from that of Brown and Henneaux \cite{Brown:1986nw}, $c = 3\ell/(2G_3)$, by $\ell_p = 2 G_3/3$. The vector has no kinetic term of its own: $\Gvt$ is linear in $\nab_\m W^\m$, so the equation of $W$ is an algebraic constraint,
\begin{equation}\label{Weq}
	-8 G^{\m\n} W_\n - 8 W^\m \nab_\n W^\n + 8 W^\n \nab_\n W^\m - 8 W^2 W^\m = 0,
\end{equation}
where we have integrated by parts the term $W^2 \nab_\m W^\m$ and used $\nab_\m (W^2) = 2 W^\n \nab_\m W_\n$. Note that \eqref{Weq} is a cubic in $W$ with no derivative of the metric beyond the Einstein tensor and no second derivative of $W$: the Weyl vector is an auxiliary field whose profile is determined by the geometry. This is the origin of most of the simplifications below.

The static, circularly symmetric solutions of \eqref{act} were found in \cite{Alkac:2025zzi}. With $\dd{s}^2 = -N^2 f \dd{t}^2 + \dd{r}^2/f + r^2 \dd{\th}^2$ and $W = w_0(r) \dd{t} + w_1(r) \dd{r}$, the reduced equations have a global symmetry that shifts the components of $W$ by multiples of the metric functions and the norm $W^2$ by a constant. The associated Noether charge decouples the equations, forces $N' = 0$, and leads to
\begin{equation}\label{bh}
	f(r) = -(m+q) + \frac{r^2}{2\b} \left( 1 - \sqrt{1 + 4\b\L_0 + \frac{4\b q}{r^2}} \right), \qquad W^2 = \text{constant},
\end{equation}
where $m$ is related to the mass and $q$ is an additional integration constant. The branch of the square root is fixed by the GR limit. At large $r$, $f \simeq -\L r^2$ with
\begin{equation}\label{Lbh}
	\L = \frac{-1 + \sqrt{1 + 4\b\L_0}}{2\b},
\end{equation}
and the solution is asymptotically AdS$_3$ for $\L_0 < 0$ and $\b \leq -1/(4\L_0)$. The constant $q$ is supported by the component $w_0$, and we will see in Section~\ref{sec:hair} what it becomes on the domain wall.

\subsection{Holographic c-theorem in the minisuperspace}\label{sec:mini}
We briefly recall the construction of \cite{Freedman:1999gp, Myers:2010xs, Sinha:2010ai} in the form used in \cite{Alkac:2023mvr, Alkac:2025xxx}. Varying \eqref{act} with respect to the metric gives equations of the form $\Psi_{\m\n} = \frac{1}{2} T_{\m\n}$, where $\Psi_{\m\n}$ comes from the gravitational part and $T_{\m\n}$ is the energy-momentum tensor of $\Lm$. On the domain wall
\begin{equation}\label{dom}
	\dd{s}^2 = e^{2A(r)} \left( -\dd{t}^2 + \dd{x}^2 \right) + \dd{r}^2,
\end{equation}
the NEC, $T_{\m\n}\z^\m\z^\n \geq 0$ for the null vector $\z = (e^{-A}, 0, 1)$, reads $T^r_{\ r} - T^t_{\ t} \geq 0$ and hence
\begin{equation}\label{NEC}
	\Psi^r_{\ r} - \Psi^t_{\ t} \geq 0.
\end{equation}
In GR with $\L_0 = -1/\ell^2$ this is $-A'' \geq 0$, which is integrated by the c-function
\begin{equation}\label{cGR}
	c(r) = \frac{1}{\ell_p A'}, \qquad c'(r) = -\frac{A''}{\ell_p A'^2} \geq 0,
\end{equation}
whose value on the vacuum $A = r/\ell$ is the central charge $c_\infty = \ell/\ell_p$.

The analysis is most easily carried out in the minisuperspace. We take the slightly more general metric
\begin{equation}\label{domgen}
	\dd{s}^2 = e^{2A(r)} \left( -\dd{t}^2 + \dd{x}^2 \right) + e^{2B(r)} \dd{r}^2,
\end{equation}
and model the matter by a free scalar, $\Lm = -\frac{1}{2}(\pd\chi)^2$ with $\chi = \chi(r)$, so that the NEC becomes the positivity of its radial kinetic energy,
\begin{equation}\label{Fdef}
	T^r_{\ r} - T^t_{\ t} = \frac{1}{2}\chi'^2 \equiv F \geq 0.
\end{equation}
A free scalar drives a flow that does not end at an IR fixed point; this is not needed, since the holographic c-theorem is the statement that the c-function is monotonic along any flow driven by matter obeying the NEC. The ansatz \eqref{domgen} is the most general field configuration invariant under the symmetries of the domain wall, translations in $t$ and $x$ and the boost in the $t$-$x$ plane, so by the principle of symmetric criticality \cite{Palais1979, Fels2002} the Euler-Lagrange equations of the reduced action $\Ired = \int \dd{r}\, \Lred[\Phi_A]$ coincide with the full field equations on the ansatz. The function $B$ is a lapse: it appears in $\Lred$ without derivatives and its equation is the Hamiltonian constraint, which is not implied by the others. It must therefore be kept and varied, and $B = 0$ can only be imposed afterwards as a choice of radial coordinate.

For the vector-tensor theory, the same symmetries dictate the form of $W$. Translations force the components to depend on $r$ only, and the boost $\x = x\pd_t + t\pd_x$ rotates the components in the $t$-$x$ plane into each other, $(\cL_\x W)_t = W_x$ and $(\cL_\x W)_x = W_t$, so that both must vanish. The most general boost-invariant Weyl vector is radial,
\begin{equation}\label{Wdom}
	W = w(r)\, \dd{r},
\end{equation}
and a radial covector depending only on $r$ is automatically closed. We stress that this is not a simplifying assumption but the definition of the problem: a relativistic RG flow is a domain wall with the full 2d Poincar\'e symmetry, and a component $W_t \neq 0$ breaks the boost and would require $g_{tt} \neq -g_{xx}$ as well. This excludes precisely the component that supports the hair of the black holes \eqref{bh}, and we return to it in Section~\ref{sec:hair}.

\section{The c-theorem}\label{sec:ctheorem}
\subsection{Reduced equations and the vacuum}\label{sec:vacuum}
Inserting \eqref{domgen}, \eqref{Wdom} and $\chi(r)$ into \eqref{act}, we obtain the reduced Lagrangian for $\Phi_A = \{A, B, w, \chi\}$. Up to total derivatives,
\begin{equation}\label{Lred}
	\Lred = e^{2A - B} \left[ -2A'^2 - \frac{1}{2}\chi'^2 - 2\L_0 e^{2B} + 2\b\, e^{-2B} w^2 \left( 2 A'^2 - 4 w A' + 4 w B' - 4 w' - w^2 \right) \right],
\end{equation}
where we used $\Gvt = 2 e^{-4B} w^2 \left( -w^2 - 4 w A' + 2 w B' - 2 A'^2 - 2 w' \right)$ on the ansatz. The Euler-Lagrange equations, evaluated at $B = 0$, are
\begin{align}
	0 &= 4\L_0 + \chi'^2 + 4A'^2 + 4A'' + 4\b\, w^4 - 8\b\, w^2 \left(A'^2 + A''\right) - 16\b\, w\, w' \left( w + A'\right), \label{EA}\\
	0 &= 4\L_0 - \chi'^2 + 4A'^2 - 4\b\, w^2 \left(3 w^2 + 8 w A' + 6 A'^2\right), \label{EB}\\
	0 &= \b\, w \left( w + A' \right)^2, \label{Ew}\\
	0 &= \chi'' + 2 A' \chi', \label{Echi}
\end{align}
coming from the variations with respect to $A$, $B$, $w$ and $\chi$ respectively. Eq.~\eqref{EB} is the Hamiltonian constraint and \eqref{Echi} is the Klein-Gordon equation, which integrates to $\chi' = \chi_0 e^{-2A}$.

The equation of the vector, \eqref{Ew}, deserves comment. It is algebraic, as anticipated, and it is a perfect square. Compare it with the analogous equation of the scalar-tensor theory \cite{Hennigar:2020fkv, Alkac:2023mvr}, which on the same ansatz reads $\frac{\dd}{\dd{r}} \left[ \a\, e^{2A} \f' (A' - \f')^2 \right] = 0$: a total derivative, whose integration introduces a constant $\l$ with $\a\, e^{2A} \f' (A' - \f')^2 = \l$. The branch $\f' = A'$ that supports the c-theorem is the one with $\l = 0$, and $\l \neq 0$ has to be excluded by regularity of the scalar at the Poincar\'e horizon $A \to -\infty$. In the vector-tensor theory there is no constant to exclude. Eq.~\eqref{Ew} has only the two branches
\begin{equation}\label{branches}
	w = 0 \qquad \text{or} \qquad w = -A' .
\end{equation}
On the first, the vector decouples and the theory reduces to GR with $\L_0 = -1/\ell^2$. On the second, the vector is locked to the warp factor along the entire flow,
\begin{equation}\label{lock}
	W = -\dd{A},
\end{equation}
which is the counterpart of $\f' = A'$. Note that \eqref{Ew} vanishes quadratically at $w = -A'$: the equation does not constrain a linear perturbation $\d w$ around this branch. We will see the meaning of this degeneracy in Section~\ref{sec:hair}.

Substituting $w = -A'$ into \eqref{EB} and \eqref{EA}, the vector drops out entirely and we are left with
\begin{align}
	0 &= 4\L_0 - \chi'^2 + 4A'^2 - 4\b\, A'^4, \label{C}\\
	0 &= 4\L_0 + \chi'^2 + 4A'^2 - 4\b\, A'^4 + 4 A'' \left( 1 - 2\b\, A'^2 \right). \label{A2}
\end{align}
The vacuum is obtained by switching off the matter, $\chi = 0$, and demanding AdS$_3$ asymptotics, $A = r/\ell$. Eq.~\eqref{A2} is then automatic and \eqref{C} gives
\begin{equation}\label{vac}
	A = \frac{r}{\ell}, \qquad W = -\frac{\dd{r}}{\ell}, \qquad \L_0 = -\frac{1}{\ell^2} + \frac{\b}{\ell^4} .
\end{equation}
This is consistent with the asymptotics of the black holes: solving \eqref{vac} for $\ell$ gives $1 + 4\b\L_0 = \left( 1 - 2\b/\ell^2 \right)^2$, and the effective cosmological constant \eqref{Lbh} equals $-1/\ell^2$ exactly when $1 - 2\b/\ell^2 \geq 0$. The bound $\b \leq -1/(4\L_0)$ of \cite{Alkac:2025zzi} is thus the condition
\begin{equation}\label{Pvac}
	P\big|_{\rm vac} \equiv 1 - \frac{2\b}{\ell^2} \geq 0,
\end{equation}
and it is saturated when the two branches of the square root in \eqref{bh} merge. In terms of the vacuum relation, $\dd{\L_0}/\dd{(1/\ell^2)} = -P|_{\rm vac}$, so the bare cosmological constant is a monotonic function of the AdS radius, and the vacuum is unique for a given $\L_0$, exactly on the branch $P > 0$; the point $P = 0$ is where two AdS$_3$ vacua with the same $\L_0$ coincide, in complete analogy with the Einstein and non-Einstein branches of Gauss-Bonnet gravity in $d \geq 5$ \cite{Boulware:1985wk}. We note in passing that \eqref{vac} also admits $\b < 0$ with $\L_0 < 0$ on the branch connected to GR, so the restriction $\b > 0$ in \cite{Alkac:2025zzi} is stronger than necessary.

The Weyl vector of the vacuum is closed and has constant norm, $W^2 = 1/\ell^2$. In the Poincar\'e patch, $z = \ell e^{-r/\ell}$, it reads $W = \dd{z}/z$.

\subsection{The c-function}\label{sec:cfunction}
Eliminating $\L_0$ between \eqref{C} and \eqref{A2}, the NEC \eqref{Fdef} takes the form
\begin{equation}\label{F}
	F = \frac{1}{2}\chi'^2 = -\left( 1 - 2\b\, A'^2 \right) A'' \geq 0 .
\end{equation}
For $\b = 0$ this is the GR condition $-A'' \geq 0$. The effective coupling $P = 1 - 2\b A'^2$ multiplying $A''$ is the function whose vacuum value appeared in \eqref{Pvac}. Following \cite{Alkac:2025xxx}, we look for a c-function whose derivative is related to $F$ as in GR, $c' = F/(\ell_p A'^2)$, and which reduces to \eqref{cGR} when the coupling is switched off. Since $\frac{\dd}{\dd{r}} \left[ \frac{1 + 2\b A'^2}{A'} \right] = -\frac{A''}{A'^2}\left(1 - 2\b A'^2\right)$, the unique function with these properties is
\begin{equation}\label{cfun}
	c(r) = \frac{1}{\ell_p A'} \left( 1 + 2\b\, A'^2 \right),
\end{equation}
and its derivative is
\begin{equation}\label{cprime}
	c'(r) = -\frac{\left( 1 - 2\b A'^2 \right) A''}{\ell_p A'^2} = \frac{F}{\ell_p A'^2} = \frac{\chi'^2}{2\ell_p A'^2} \geq 0 .
\end{equation}
This is the holographic c-theorem for the vector-tensor theory: the function \eqref{cfun} is monotonically increasing towards the UV along any flow driven by matter obeying the NEC, for any value of $\b$, and on both branches of \eqref{branches}. The sign of $P$ decides whether the geometry is GR-like. For $P > 0$ the NEC gives $A'' \leq 0$ as in GR, while for $P < 0$ it gives $A'' \geq 0$; in both cases $c' \geq 0$.

The value of the c-function at the UV fixed point is the central charge,
\begin{equation}\label{cinf}
	c_\infty = \frac{\ell}{\ell_p} \left( 1 + \frac{2\b}{\ell^2} \right) .
\end{equation}
It is linear in the coupling, like the vacuum relation \eqref{vac}, while the c-function depends on $\b$ non-linearly through $A'(r)$ along the flow. Positivity of the central charge requires $\b > -\ell^2/2$, and together with the branch condition \eqref{Pvac} this restricts the coupling to
\begin{equation}\label{window}
	-\frac{\ell^2}{2} < \b \leq \frac{\ell^2}{2}, \qquad \text{i.e.} \qquad -\frac{3}{2\ell^2} < \L_0 \leq -\frac{1}{2\ell^2} ,
\end{equation}
a window around the GR value $\L_0 = -1/\ell^2$.

The combination $1 + 2\b A'^2$ has a geometric reading. The Lagrangian depends on the Riemann tensor through $R - 4\b\, G^{\m\n}W_\m W_\n$, and the Wald density $\frac{\pd\cL}{\pd R_{\m\n\r\s}}\e_{\m\n}\e_{\r\s}$ on a slice of constant $t$ and $r$, with $\e_{\m\n}$ its binormal, is proportional to $1 + 2\b\, W_r W^r$ on the domain wall: the Ricci term in $G^{\m\n}W_\m W_\n$ does not contribute for a vector in the $t$-$r$ plane, and the $R\, W^2$ term gives $2\b W^2$ in units of the GR value. On the branch \eqref{lock} this is $1 + 2\b A'^2$, so that \eqref{cfun} is the GR c-function with $1/G_3$ replaced by the Wald density of the slice, and the positivity of $c_\infty$ is the positivity of the effective Planck mass on the vacuum. This is the same structure found at all orders in the scalar-tensor theory \cite{Alkac:2025xxx}, where $c(r)$ is $1/(\ell_p A')$ times the coefficient of the Ricci scalar in the resummed Lagrangian.

\subsection{Symmetries of the vacuum}\label{sec:symmetries}
The vector profile \eqref{vac} has the same consequence for the symmetries of the vacuum as the linear scalar profile of the scalar-tensor theory. A Killing vector $\x$ of AdS$_3$ is a symmetry of the vacuum only if it also leaves $W$ invariant. Since $W$ is closed, $\cL_\x W = \dd{(\x^\m W_\m)} = -\dd{(\x^r)}/\ell$, so $\x$ is a symmetry if and only if $\x^r$ is constant. In the Poincar\'e patch, the generators of AdS$_3$ are the translations $\pd_t$, $\pd_x$, the boost, the dilatation $t\pd_t + x\pd_x + z\pd_z$, and the two special conformal transformations, with $\x^z = 2 (b\cdot y)\, z$ for the latter, where $y = (t,x)$. Hence $\x^r = -\ell\, \x^z/z$ is constant for the translations, the boost and the dilatation, and depends on $t$ and $x$ for the special conformal transformations, which are broken. The condition is slightly stronger than in the scalar case, where the Lagrangian depends on $\f$ only through derivatives and $\x$ is only required to shift $\f$ by a constant; for the vector, $W$ enters the Lagrangian algebraically and must itself be invariant. The two conditions happen to coincide. The dual theory is therefore scale-invariant but not conformal, and the central charge \eqref{cinf} has to be defined as the coefficient of the logarithmic divergence of the on-shell action on a curved boundary, which we now compute.

\subsection{Central charge from the on-shell action}\label{sec:anomaly}
In two dimensions the central charge is the coefficient of the Weyl anomaly, $\langle T^\m_{\ \m} \rangle = -\frac{c}{24\pi}R$, so that on a sphere of radius $a$ the partition function behaves as $\log Z = \frac{c}{3}\log a + \dots$. Holographically, this logarithm appears as a divergence of the Euclidean on-shell action $I_E = -\frac{1}{\ell_p}\int \dd^3x \sqrt{g}\, \cL$ evaluated with a cut-off at $r = r_c$ \cite{Henningson:1998gx}; the power-law divergences are cancelled by surface terms and counterterms \cite{Balasubramanian:1999re, Emparan:1999pm} and we do not need them. We define the boundary theory on S$^2$ and take the $SO(3)$-symmetric ansatz
\begin{equation}\label{eucans}
	\dd{s}^2 = \cN^2(r)\, \dd{r}^2 + \cR^2(r) \left( \dd{\th}^2 + \sin^2\th\, \dd{\vf}^2 \right), \qquad W = w(r)\, \dd{r},
\end{equation}
which is the most general configuration with this symmetry: the angular components of $W$ would single out a direction on the sphere. The function $\cN$ is the lapse, so both metric functions are kept in the reduced action for $\Phi_A = \{\cN, \cR, w\}$ and varied; the gauge $\cR = r$ is imposed afterwards. The equation of the vector is again algebraic,
\begin{equation}\label{wE}
	0 = \b\, w \left( r w + 1 - \cN \right) \left( r w + 1 + \cN \right),
\end{equation}
and the constraint, from the variation with respect to $\cN$, reads
\begin{equation}\label{NE}
	0 = \L_0 r^2 \cN^4 - \cN^4 + \cN^2 - \b\left( 3 r^2 w^4 + 8 r w^3 + 6 w^2 \right) + 2\b\, \cN^2 w^2 .
\end{equation}
The equation for $\cR$ is implied by these two. Besides the GR branch $w = 0$, the root of \eqref{wE} that is regular at the origin, where $\cN(0) = 1$ and $w$ must vanish for a smooth $SO(3)$-symmetric vector, is
\begin{equation}\label{wsol}
	w = \frac{\cN - 1}{r} .
\end{equation}
Substituting into \eqref{NE} gives a quadratic equation for $\cN^2$,
\begin{equation}\label{NEquad}
	0 = \left( \L_0 r^4 - r^2 \right)\cN^4 + \left( r^2 + 2\b \right)\cN^2 - \b\left( \cN^4 + 1 \right),
\end{equation}
and with $\L_0$ given by \eqref{vac} the root continuously connected to GR is
\begin{equation}\label{Nsol}
	\cN = \frac{\ell}{\sqrt{r^2 + \ell^2}}, \qquad w = \frac{1}{r}\left( \frac{\ell}{\sqrt{r^2 + \ell^2}} - 1 \right) = -\frac{1}{r} + \frac{\ell}{r^2} + \cO\!\left( r^{-3} \right).
\end{equation}
The metric is exactly H$^3$ of radius $\ell$, and the vector is the gradient $W = -\dd\log\left( \ell + \sqrt{r^2 + \ell^2} \right)$, whose asymptotic behaviour $w \simeq -1/r = -\dd{(\log r)}/\dd{r}$ matches the vacuum profile $W = -\dd{A}$ of the Poincar\'e patch, where $A \simeq \log r$ at large $r$ in these coordinates. Inserting \eqref{Nsol} into the reduced Lagrangian, the on-shell integrand takes the compact form
\begin{equation}\label{integrand}
	\cN \cR^2 \cL = \frac{4\left[ \b\,\ell - \b\sqrt{r^2 + \ell^2} - \ell\, r^2 \right]}{\ell^2\sqrt{r^2 + \ell^2}} = -\frac{4r}{\ell} - \frac{4\b}{\ell^2} + 2\left( 1 + \frac{2\b}{\ell^2} \right)\frac{\ell}{r} + \cO\!\left( r^{-2} \right) .
\end{equation}
The first two terms give power-law divergences; the $1/r$ term, after the angular integral $4\pi$, gives
\begin{equation}\label{Ilog}
	\Ilog = -\frac{8\pi\ell}{\ell_p} \left( 1 + \frac{2\b}{\ell^2} \right) \log\left( \frac{r_c}{\ell} \right) .
\end{equation}
For GR the same computation gives $\Ilog = -\frac{8\pi\ell}{\ell_p}\log(r_c/\ell)$, corresponding to $c = \ell/\ell_p$. Since the logarithmic divergence is linear in the central charge, the ratio of the two coefficients gives
\begin{equation}\label{ratio}
	\frac{c}{c_{\rm GR}} = 1 + \frac{2\b}{\ell^2} ,
\end{equation}
in exact agreement with the UV value \eqref{cinf} of the c-function. We note that the boundary value of the on-shell Lagrangian, $\cL_0 = -\frac{4}{\ell^2}\left( 1 + \frac{4\b}{\ell^2} \right)$, is not proportional to the central charge: it is the $1/r^2$ tail of $\cL$, with coefficient $-4\b/\ell$, that corrects the coefficient of the logarithm from the naive $\ell\cL_0/(-4)$ to \eqref{ratio}. The same phenomenon occurs in the scalar-tensor theory \cite{Alkac:2025xxx}.

\section{Relation to the scalar-tensor theory}\label{sec:scalar}
\subsection{An identity on gradient configurations}\label{sec:identity}
The results of Section~\ref{sec:ctheorem} are strikingly close to those of the scalar-tensor 3d Einstein-Gauss-Bonnet theory, whose regularized invariant is \cite{Hennigar:2020fkv}
\begin{equation}\label{Gst}
	\Gst = 4 G^{\m\n} \pd_\m\f\, \pd_\n\f - 4 (\pd\f)^2 \square\f + 2 (\pd\f)^4 .
\end{equation}
With the theory $R - 2\L_0 + \a\,\Gst$, the c-function, vacuum relation and central charge are \cite{Alkac:2023mvr, Alkac:2025xxx}
\begin{equation}\label{stres}
	c(r) = \frac{1 - 2\a A'^2}{\ell_p A'}, \qquad \L_0 = -\frac{1}{\ell^2} - \frac{\a}{\ell^4}, \qquad c_\infty = \frac{\ell}{\ell_p}\left( 1 - \frac{2\a}{\ell^2} \right),
\end{equation}
which are \eqref{cfun}, \eqref{vac} and \eqref{cinf} with $\b \to -\a$. The reason is a simple identity. For a pure gradient Weyl vector, $W_\m = -\pd_\m\p$, one has $W^2 = (\pd\p)^2$ and $\nab_\m W^\m = -\square\p$, so that term by term
\begin{equation}\label{identity}
	\Gvt\big[ W_\m = -\pd_\m\p \big] = -\left[ 4 G^{\m\n}\pd_\m\p\,\pd_\n\p - 4(\pd\p)^2\square\p + 2(\pd\p)^4 \right] = -\Gst[\p] .
\end{equation}
This is the statement that a Weyl geometry with an exact Weyl vector is a conformal rescaling of a Riemannian one, $\widetilde{\G}^\a_{\m\n}$ with $W = -\dd{\p}$ being the Levi-Civita connection of $e^{-2\p}g_{\m\n}$, so that on gradient configurations the Weyl regularization of \cite{Charmousis:2025jpx} reduces to the conformal regularization of \cite{Fernandes:2020nbq, Lu:2020iav, Hennigar:2020lsl}, up to the sign fixed by the direction of the rescaling. On both ans\"atze used in Section~\ref{sec:ctheorem}, the domain wall \eqref{Wdom} and the $SO(3)$-symmetric metric \eqref{eucans}, symmetry forces $W$ to be radial and hence a gradient. The identity \eqref{identity} then holds off-shell on the whole minisuperspace, and the vector-tensor theory with coupling $\b$ coincides there with the scalar-tensor theory with $\a = -\b$, with the dictionary $\f' = -w$.

The two theories are nevertheless not identical even on the minisuperspace, because the variational principles differ. The reduced Lagrangians agree as functions, $\Lred^{\rm vt}[w] = \Lred^{\rm st}[\f' = -w]$, but varying with respect to $w$ gives $\pd\Lred/\pd w = 0$, while varying with respect to $\f$ gives $\frac{\dd}{\dd{r}}(\pd\Lred/\pd\f') = 0$, i.e.\ $\pd\Lred/\pd\f' = \l$ for a constant $\l$. The vector theory is thus the scalar theory with the integration constant of the shift-symmetry current set to zero. This is why \eqref{Ew} is algebraic, why it coincides with the integrated scalar equation at $\l = 0$, and why no regularity argument is needed to discard the singular sector $\l \neq 0$: that sector does not exist in the vector-tensor theory. On the sphere, the same remark applies to \eqref{wE}, which is the scalar equation $\cN^2 = (r\f' - 1)^2$ of \cite{Alkac:2025xxx} with the integration constant already removed. In this sense the c-theorem for the vector-tensor theory follows from, and slightly sharpens, the one for the scalar-tensor theory.

The identity also explains the sign of the window \eqref{window}. In the scalar-tensor theory the central charge is lowered by a positive coupling, $c_\infty = \frac{\ell}{\ell_p}(1 - 2\a/\ell^2)$, and becomes negative for $\a > \ell^2/2$; in the vector-tensor theory it is raised by a positive $\b$, and the branch condition $P \geq 0$ bounds $\b$ from above instead. Of course, the identification $\a = -\b$ is not a symmetry of the full theories, which differ as soon as $W$ has a non-gradient component: the hairy black holes \eqref{bh} are supported by $W = w_0\dd{t} + w_1\dd{r}$, which is not closed for $w_0 \neq 0$.

\subsection{Adding the scalar-tensor invariant}\label{sec:mixed}
The identity suggests considering both invariants at once, which is the theory in which regular black holes were found \cite{Alkac:2025zzi, Alkac:2025jhx},
\begin{equation}\label{actmix}
	I = \frac{1}{\ell_p}\int \dd^3x \sqdet \left[ R - 2\L_0 + \a\,\Gst + \b\,\Gvt - \frac{1}{2}(\pd\chi)^2 \right] .
\end{equation}
On the domain wall \eqref{domgen} with $\f = \f(r)$ and $W = w(r)\dd{r}$, the Euler-Lagrange equations for $\Phi_A = \{A, B, w, \f, \chi\}$ at $B = 0$ are
\begin{align}
	0 &= 4\L_0 + \chi'^2 + 4A'^2 + 4A'' + 4\b\, w^4 - 8\b\, w^2\left( A'^2 + A'' \right) - 16\b\, w\, w'\left( w + A' \right) \nn\\
	&\qquad + 8\a\,\f'^2\left( A'^2 + A'' \right) + 16\a\,\f'\f''\left( A' - \f' \right) - 4\a\,\f'^4, \label{Amix}\\
	0 &= 4\L_0 - \chi'^2 + 4A'^2 - 4\b\, w^2\left( 3w^2 + 8wA' + 6A'^2 \right) + 4\a\,\f'^2\left( 3\f'^2 - 8\f'A' + 6A'^2 \right), \label{Bmix}\\
	0 &= \b\, w\left( w + A' \right)^2, \label{wmix}\\
	0 &= \frac{\dd}{\dd{r}}\left[ \a\, e^{2A}\f'\left( A' - \f' \right)^2 \right], \label{phimix}\\
	0 &= \chi'' + 2A'\chi' . \label{chimix}
\end{align}
The vector and the scalar do not appear in each other's equations: \eqref{wmix} is \eqref{Ew}, and \eqref{phimix} is the scalar equation of \cite{Alkac:2023mvr}, whose integration constant we set to zero by regularity as there. Each field therefore has two branches, trivial or locked to the warp factor, and the domain wall sector of the theory splits into four,
\begin{equation}\label{sectors}
	(w, \f') \in \left\{ (0,0),\ (0, A'),\ (-A', 0),\ (-A', A') \right\} .
\end{equation}
In all four, the remaining equations \eqref{Amix}, \eqref{Bmix} take the form \eqref{C}, \eqref{A2} with $\b$ replaced by an effective coupling
\begin{equation}\label{gamma}
	\g = 0, \qquad \g = -\a, \qquad \g = \b, \qquad \g = \b - \a ,
\end{equation}
respectively. This is again the identity \eqref{identity}: in the fully locked sector $W = -\dd{A} = -\dd{\f}$, so that $\a\,\Gst + \b\,\Gvt = (\a - \b)\,\Gst[\f] = -\g\,\Gst[\f]$ on the minisuperspace, and the two invariants are distinguished only by the sign with which they enter $\g$. The analysis of Section~\ref{sec:ctheorem} then goes through verbatim. In the sector with effective coupling $\g$,
\begin{equation}\label{mixres}
	F = -\left( 1 - 2\g A'^2 \right) A'' \geq 0, \qquad c(r) = \frac{1 + 2\g A'^2}{\ell_p A'}, \qquad \L_0 = -\frac{1}{\ell^2} + \frac{\g}{\ell^4}, \qquad c_\infty = \frac{\ell}{\ell_p}\left( 1 + \frac{2\g}{\ell^2} \right),
\end{equation}
with $c'(r) = \chi'^2/(2\ell_p A'^2) \geq 0$ along any flow obeying the NEC. The on-shell action on S$^2$ is computed as in Section~\ref{sec:anomaly}: on the ansatz \eqref{eucans} with $\f(r)$, the equations for $w$ and $\f$ are again \eqref{wE} and the integrated scalar equation, the fully locked sector has $w = -\f' = (\cN - 1)/r$ on $\cN = \ell/\sqrt{r^2 + \ell^2}$ with $\L_0 = -\frac{1}{\ell^2} + \frac{\b - \a}{\ell^4}$, and the $1/r$ coefficient of $\cN\cR^2\cL$ is $2\ell\left[ 1 + 2(\b - \a)/\ell^2 \right]$, reproducing $c_\infty$ of \eqref{mixres} with $\g = \b - \a$.

For a given $\L_0 < 0$ the four sectors have, in general, four different AdS radii and hence four different central charges, and flows in different sectors are flows of different scale-invariant theories with the same bulk action. The two couplings can also conspire. For $\a = \b$, the choice that produces the regular black holes of \cite{Alkac:2025zzi, Alkac:2025jhx}, the fully locked sector has $\g = 0$: the vacuum relation, the c-function and the central charge are exactly those of GR, with $\ell^2 = -1/\L_0$, although both the vector and the scalar have non-trivial profiles. This is consistent with the effective cosmological constant $\L = \L_0$ found in \cite{Alkac:2025zzi} for this case, and it means that the holographic RG flows of the regular black hole theory are indistinguishable from those of GR. The regularization of the singularity lives entirely in the $W_t$ sector that the c-theorem does not see.

Two remarks on the vacuum structure of \cite{Alkac:2025zzi} follow from \eqref{mixres}. First, the effective cosmological constant of the branch connected to GR is $\L = -1/\ell^2$ with $\L_0 = -\frac{1}{\ell^2} + \frac{\b - \a}{\ell^4}$, i.e.
\begin{equation}\label{Leffmix}
	\L = \frac{1 - \sqrt{1 - 4(\a - \b)\L_0}}{2(\a - \b)} ,
\end{equation}
which reduces to the GR value as $\a, \b \to 0$. The root with the opposite sign of the square root diverges in this limit and corresponds to the other branch; the metric function of \cite{Alkac:2025zzi} for $\a \neq \b$ should be read with the sign of the square root chosen so that its asymptotics reproduce \eqref{Leffmix}. Second, the possibility of a negative effective cosmological constant with a positive bare one, noted in \cite{Alkac:2025zzi}, requires $\g/\ell^2 > 1$, i.e.\ $P|_{\rm vac} = 1 - 2\g/\ell^2 < -1$. Such vacua lie on the branch where the two roots have exchanged roles, in the same sense as the non-Einstein branch of Gauss-Bonnet gravity, and we regard the branch connected to GR, on which $\L_0 < 0$ is required, as the physical one.

\section{What the c-theorem sees of the hair}\label{sec:hair}
\subsection{The orbit of the global symmetry on the vacuum}\label{sec:orbit}
The black holes \eqref{bh} are supported by a time component of the Weyl vector, which the domain wall excludes. To see what this sector becomes at the level of the vacuum, we relax the boost and consider the most general translation-invariant configuration with a diagonal metric,
\begin{equation}\label{lifans}
	\dd{s}^2 = -e^{2A(r)}\dd{t}^2 + e^{2C(r)}\dd{x}^2 + e^{2B(r)}\dd{r}^2, \qquad W = w_0(r)\,\dd{t} + w_1(r)\,\dd{r},
\end{equation}
and derive the Euler-Lagrange equations for $\Phi_A = \{A, C, B, w_0, w_1\}$, so that the $tt$ and $xx$ equations are kept independent. On the AdS$_3$ metric $A = C = r/\ell$, $B = 0$, the ansatz $W = a\, e^{A}\dd{t} + b\,\dd{r}$ with constants $a, b$ solves all five equations provided
\begin{equation}\label{family}
	a\,\ell = \pm\left( 1 + b\,\ell \right), \qquad \L_0 = -\frac{1}{\ell^2} + \frac{\b}{\ell^4} ,
\end{equation}
for any value of $b$. Writing $b\ell = \k - 1$, the vacuum is dressed by a one-parameter family of Weyl vectors,
\begin{equation}\label{kappafam}
	W_\k = \frac{\k}{\ell}\, e^{r/\ell}\,\dd{t} + \frac{\k - 1}{\ell}\,\dd{r}, \qquad W_\k^2 = \frac{1 - 2\k}{\ell^2},
\end{equation}
all with the same relation between $\L_0$ and $\ell$. The family is the orbit, evaluated on the vacuum, of the global symmetry of the reduced equations found in \cite{Alkac:2025zzi}, which shifts the components of $W$ by constant multiples of the metric functions and the norm by a constant. The spacelike point $\k = 0$, $W = -\dd{r}/\ell$, is the branch of Section~\ref{sec:ctheorem}; $\k = 1$ is the timelike $W = e^{r/\ell}\dd{t}/\ell = \dd{t}/z$; $\k = 1/2$ is null. The hair parameter $q$ of the black holes, which measures the departure of $W$ from the $w_0 = 0$ configuration, becomes on the vacuum the position along this orbit.

Only the point $\k = 0$ is invariant under the boost, and only there does the c-theorem of Section~\ref{sec:ctheorem} apply. The rest of the orbit preserves translations and the dilatation $(t, x, z) \to \l\,(t, x, z)$, since $\dd{t}/z$ is scale-invariant, but not the boost, which rotates $\dd{t}$ into $\dd{x}$, nor the special conformal transformations. These are vacua of scale-invariant but Lorentz-violating theories, with a timelike or null vector condensate. Away from the fixed point, however, the orbit collapses. On the domain wall with $A = C$ and $w_1 = -A'$, the equation for $w_0$ reduces to $\b\, w_0^3 = 0$ whenever $A'' \neq 0$, so that a flow driven by the NEC cannot be dressed with a time component, and the perfect square in \eqref{Ew} is precisely the remnant of \eqref{family} at $w_0 = 0$: a vector equation with a simple zero at $w = -A'$ would have fixed the vector uniquely in terms of the metric and left no room for the family. The parameter of the family is pure symmetry rather than an independent charge, which is the same conclusion reached for the black holes from their thermodynamics \cite{Alkac:2026xx}.

\subsection{A null Weyl vector}\label{sec:null}
The black holes can also be obtained with an ansatz in which the norm of the Weyl vector vanishes on-shell, which is the route followed in \cite{Liu:2025dqg} and corresponds to the point $\k = 1/2$ of the orbit. It is natural to ask whether a null $W$, with both $W_t$ and $W_r$ non-zero, could support a c-theorem of its own. It cannot, for a structural reason. We impose $W^2 = 0$, i.e.\ $w_0 = \pm e^{A} w_1$, on the ansatz \eqref{lifans} with the matter scalar $\chi$, keeping the $tt$ and $xx$ equations independent.

On a boost-invariant metric, $A = C$, the two vector equations reduce to
\begin{equation}\label{nulliso}
	w_1' + 2w_1A' + A'^2 + A'' = 0, \qquad w_1' + 2w_1A' + A'^2 = 0,
\end{equation}
so that $A'' = 0$ and the warp factor cannot run. One may still try to carry all the running in $W$ and $\chi$; with $A = r/\ell$ the $A = C$ equations admit $w_1 = -\frac{1}{2\ell} + k\, e^{-2r/\ell}$ with $\chi' = c\, e^{-2r/\ell}$. This is not a solution, however: a null $W$ with $W_t \neq 0$ breaks the boost, so $A = C$ is not a consistent truncation, and the $xx$ equation, which that truncation loses, together with the $tt$ equation and the constraint gives $16\b k^2 + c^2\ell^2 = 0$ and $48\b k^2 - c^2\ell^2 = 0$. Hence $k = c = 0$ and one is back on the vacuum.

With independent warp factors the vector equations do admit non-trivial profiles, since they reduce to
\begin{equation}\label{nullaniso}
	C'' = C'\left( A' - C' \right), \qquad w_1' = -\left( A' + C' \right) w_1 - A'C' .
\end{equation}
Substituting these into the metric equations, the difference between the $tt$ equation and the Hamiltonian constraint, which is the combination that reduces to the NEC on the domain wall, becomes
\begin{equation}\label{nullNEC}
	\cE_{tt} - \cE_{rr} = -\chi'^2 .
\end{equation}
The matter is forced to be trivial along any such configuration. A null Weyl vector contributes nothing to the combination $\Psi^r_{\ r} - \Psi^t_{\ t}$ that the NEC constrains, so it cannot absorb the radial kinetic energy of the matter, which is the only input of the holographic c-theorem. This is the opposite of the spacelike branch $W = -\dd{A}$, where this combination is $-(1 - 2\b A'^2)A''$ and the flow is driven by $\chi'^2$ through it. The null sector therefore consists only of matter-free configurations, among which there may be anisotropic vacua with $A \neq C$ solving \eqref{nullaniso} and the remaining equations with $\chi = 0$, but it does not support RG flows, and the spacelike branch of Section~\ref{sec:ctheorem} is the only one that does. From this angle, the degeneracy of the vector equation is harmless for the c-theorem: the directions in which \eqref{Ew} is degenerate are exactly those that cannot carry a flow.

\section{Summary and outlook}\label{sec:summary}
We have shown that the 3d vector-tensor Einstein-Gauss-Bonnet theory of \cite{Alkac:2025zzi} admits a holographic c-theorem for arbitrary values of its coupling. On the domain wall the Weyl vector is radial by symmetry, its equation is the algebraic perfect square $\b\,w(w + A')^2 = 0$, and on the non-trivial branch $W = -\dd{A}$ the NEC reads $F = -(1 - 2\b A'^2)A'' \geq 0$, which is integrated by the c-function $c = (1 + 2\b A'^2)/(\ell_p A')$. The central charge $c_\infty = \frac{\ell}{\ell_p}(1 + 2\b/\ell^2)$ is linear in the coupling and matches an exact computation of the logarithmic divergence of the on-shell action on H$^3$, where the Weyl vector is the gradient $-\dd\log(\ell + \sqrt{r^2 + \ell^2})$. The dual theory is scale-invariant but not conformal, and the bound on the coupling found in \cite{Alkac:2025zzi} is the positivity of the effective coupling $P = 1 - 2\b/\ell^2$ on the vacuum, which selects the branch connected to GR. The identity $\Gvt[-\dd\p] = -\Gst[\p]$ on gradient configurations relates all these results to those of the scalar-tensor theory with $\a \to -\b$, with the sharpening that the shift-current constant of the scalar is set to zero by the vector equation rather than by regularity. In the theory with both invariants the domain wall sector splits into four branches with effective couplings $0$, $-\a$, $\b$, $\b - \a$, and the regular black hole point $\a = \b$ is indistinguishable from GR along any flow.

The hair of the black holes is invisible to the c-theorem, in a precise sense. The vacuum is dressed by a one-parameter family $W_\k$ of Weyl vectors of constant norm, the orbit of the global symmetry of \cite{Alkac:2025zzi}, but only its boost-invariant member can carry a flow, and the null member, which underlies the construction of \cite{Liu:2025dqg}, cannot absorb the radial kinetic energy of the matter at all. This is the holographic counterpart of the thermodynamic statement that $q$ is a secondary hair \cite{Alkac:2026xx}.

Several directions remain open. The identity \eqref{identity} suggests that the Weyl regularization of the cubic Lovelock invariant \cite{Alkac:2022fuc}, once written, reduces on gradient configurations to minus the scalar-tensor one, in which case an all-orders vector-tensor c-theorem would follow from the proof of \cite{Alkac:2025xxx} with $c_n \to (-1)^{n+1}c_n$, and the resummed theories of \cite{Fernandes:2025eoc, Eichhorn:2025pgy} would acquire vector-tensor cousins with the signs of the odd orders reversed; whether this holds at cubic order is a concrete computation. The boost-breaking members of the family $W_\k$ are vacua of Lorentz-violating scale-invariant theories, and it would be interesting to know whether anisotropic flows between them exist and whether a monotonic quantity of the Lifshitz type can be constructed for them. Finally, the microscopic derivation of the entropy of the hairy black holes through the soliton prescription of \cite{Correa:2010hf, Correa:2011dt}, which has been successful for the scalar-tensor theory \cite{Alkac:2024hvu}, should now be tried with the ground state identified within the family $W_\k$, where the position along the orbit is fixed by the hair of the black hole whose entropy is being reproduced.

\paragraph{Acknowledgements} Claude Opus (Anthropic) was used for symbolic computations under the author's direction, and for drafting and editing the manuscript. The author has verified all results and takes full responsibility for the content of the paper.

\bibliographystyle{utphys}
\bibliography{ref}
\end{document}